\documentclass[%
 reprint,
 superscriptaddress,
 amsmath,amssymb,
aps,
]{revtex4-2}
\usepackage{mathtools}
\usepackage{booktabs}

\usepackage{graphicx}
\usepackage{dcolumn}
\usepackage{bm}
\usepackage{xcolor}
\usepackage{algpseudocode}
\usepackage{hyperref}

\begin{document}

\preprint{APS/123-QED}

\title{Bayesian Optimal Experimental Design for Time-zero determination}

\author{Samuel Klein}
\author{Zhe Zhang}
\author{Dylan Kennedy}
\author{Surjendu Bhattacharyya}
\author{Xinxin Cheng}
\author{Sharon Philip}
\author{Auralee Edelen}
\author{Robert Joel England}
\affiliation{SLAC National Accelerator Laboratory, Menlo Park, California, 94025, USA }
\author{Daniel Ratner}
\affiliation{Computational Sciences and Technology Division, Thomas Jefferson National Accelerator Facility, Newport News, Virginia 23606, USA}
\affiliation{Department of Physics, Old Dominion University, Norfolk, Virginia 23529, USA}
\author{Ryan Roussel}
 \email{rroussel@slac.stanford.edu}
\author{Sean Gasiorowski}
 \email{sgaz@slac.stanford.edu}
\author{Fuhao~Ji}
 \email{fuhaoji@slac.stanford.edu}
\affiliation{SLAC National Accelerator Laboratory, Menlo Park, California, 94025, USA }

\date{\today}

\begin{abstract}

Accurate determination of the temporal overlap between optical pump and electron probe pulses is a prerequisite for ultrafast electron diffraction (UED) experiments. Conventional approaches rely on iterative human-guided delay scans requiring approximately 250 measurements with manual interpretation, imposing significant overhead on experimental throughput and reproducibility. Here we demonstrate fully autonomous closed-loop time-zero determination at the SLAC MeV-UED facility using Bayesian optimal experimental design (BOED), achieving sub-100~fs temporal precision within 50 measurements, a fivefold improvement in measurement efficiency over conventional methods. 
Using the Debye--Waller suppression of Bragg peak intensities in a photo-excited bismuth thin film as the observable, we implement and compare two BOED approaches: an amortized method using a pre-trained neural posterior sampling model that enables real-time inference, and an online Bayesian method that optimizes an acquisition function to determine the most informative next measurement.
Both approaches are paired with automated uncertainty quantification routines, enabling objective convergence criteria absent in manual methods; when a beam realignment shifted time-zero by 0.5~ps, both methods automatically re-established the new time-zero.
The automated framework applies directly to UED and X-ray free-electron-laser facilities, supporting time-resolved studies of ultrafast phenomena including coherent phonon dynamics, photoinduced phase transitions, and non-equilibrium carrier--lattice coupling in quantum materials.

\end{abstract}

\maketitle

\section{Introduction}

Ultrafast electron diffraction (UED) is a powerful tool for studying transient atomic-scale structural dynamics in chemistry, condensed matter physics, and materials under extreme conditions~\cite{UEDRMP}. 
A UED measurement is performed in a pump--probe configuration where a short laser pulse photoexcites the specimen at a ``time-zero'' $T_0$ initiating the dynamics of interest, while a delayed electron pulse probes the resulting structure at a time $T_e$. 
By recording diffraction patterns as the pump--probe delay $\Delta t = T_e - T_0$ is varied from negative to positive values, one obtains a sequence of temporal snapshots of the atomic structural evolution, from the initial equilibrium through the photoinduced transient. 
Every pump--probe UED experiment requires an accurate estimation of time-zero as it sets the absolute temporal reference against which all dynamics are measured. 
Because acquiring sufficient signal-to-noise typically requires hours of integration, and because slow drifts of the system shift time-zero over the course of a measurement, time-zero must be determined precisely at the start of an experiment and re-calibrated periodically during long runs to preserve temporal resolution.

At the SLAC MeV-UED facility~\cite{MEVUED}, time-zero is currently determined by pump--probe delay scans on a diagnostic sample such as polycrystalline bismuth. 
A coarse, uniformly stepped scan of the delay stage over a wide range is acquired, the differential diffraction signal versus delay is extracted offline, and the onset of the transient is identified either by eye or by fitting an exponential decay that requires the judgment of expert staff or well-trained users. 
The scan window is then narrowed and the procedure repeated until the time-zero precision reaches better than 100~fs. 
In practice these multi-pass scans consume on the order of 250 measurements to reach a 95\% confidence interval (CI) width of approximately 0.4~ps on $T_0$.
While effective, this workflow has clear disadvantages. 
For example, uniform sampling expends many measurements on uninformative regions far before the onset, while undersampling the onset region that actually constrains time-zero. 
Onset identification also relies on human interpretation that is not continuously available during 24 hours of operation. 
Further, the progressive zoom-in requires several scans at different ranges and step sizes, adding overhead to data acquisition and transfer. 
These limitations motivate an automated, algorithmic approach that determines time-zero efficiently and reproducibly with minimal human input.

Adaptive experimental design offers a solution to this problem~\cite{rainforth2024}.
Rather than sampling the delay axis on a fixed uniform grid, a sequential Bayesian strategy maintains a probabilistic estimate of the target and selects each successive measurement to obtain maximal information gain, concentrating measurements where they most reduce uncertainty about parameters of interest~\cite{rainforth2024}. Bayesian active learning has been demonstrated for multi-objective accelerator  tunings at MeV-UED~\cite{ji2024}; time-zero determination, by contrast, is an inference rather than an optimization problem.

In this work, we develop and compare two complementary Bayesian optimal experimental design (BOED) methods for time-zero determination at MeV-UED. 
These methods are built on a common physics-based forward model of the pump--probe transient of photoexcited bismuth. 
The first method is an online Bayesian method where the posterior over all model parameters is updated after each measurement and the next delay is chosen to maximize the expected information gain (EIG) about them. 
This approach performs an information-maximizing selection of measurements, at the cost of a per-measurement inference and acquisition-optimization step whose runtime is comparable to that of three measurements. 
The second is an \emph{amortized} approach that eliminates the per-step optimization cost. 
In this approach, a posterior neural network is trained offline on simulated data generated using the forward model. 
While taking data, the posterior network maps the running history of measurements to a full posterior over time-zero and proposes the next delay to measure in a single forward pass, enabling real-time, closed-loop operation at the beamline. 
Deployed at SLAC MeV-UED, both approaches experimentally demonstrate the ability to determine time-zero to sub-100~fs precision within approximately 50 measurements, a fivefold improvement in measurement efficiency over the conventional workflow. 
The BOED approaches are also paired with automatic uncertainty quantification on the inferred value, yielding a quantitative convergence criterion in place of the subjective ``by-eye'' judgment of standard, manual approaches. When a beam realignment shifted time-zero by 0.5~ps during the campaign, both BOED methods recovered the new time-zero without operator intervention. Determining time-zero is the first step of every pump--probe experiment, and the fivefold reduction in measurement cost makes frequent re-determination practical throughout a beam time, maintaining an accurate temporal reference against drift. The framework transfers directly to other diagnostic samples and to X-ray free-electron-laser facilities~\cite{bostedt2016}, and represents a step toward autonomous calibration and operation of ultrafast scientific facilities.

\section{Experimental methods}

\begin{figure*}[t]
\centering
\includegraphics[width=0.9\textwidth]{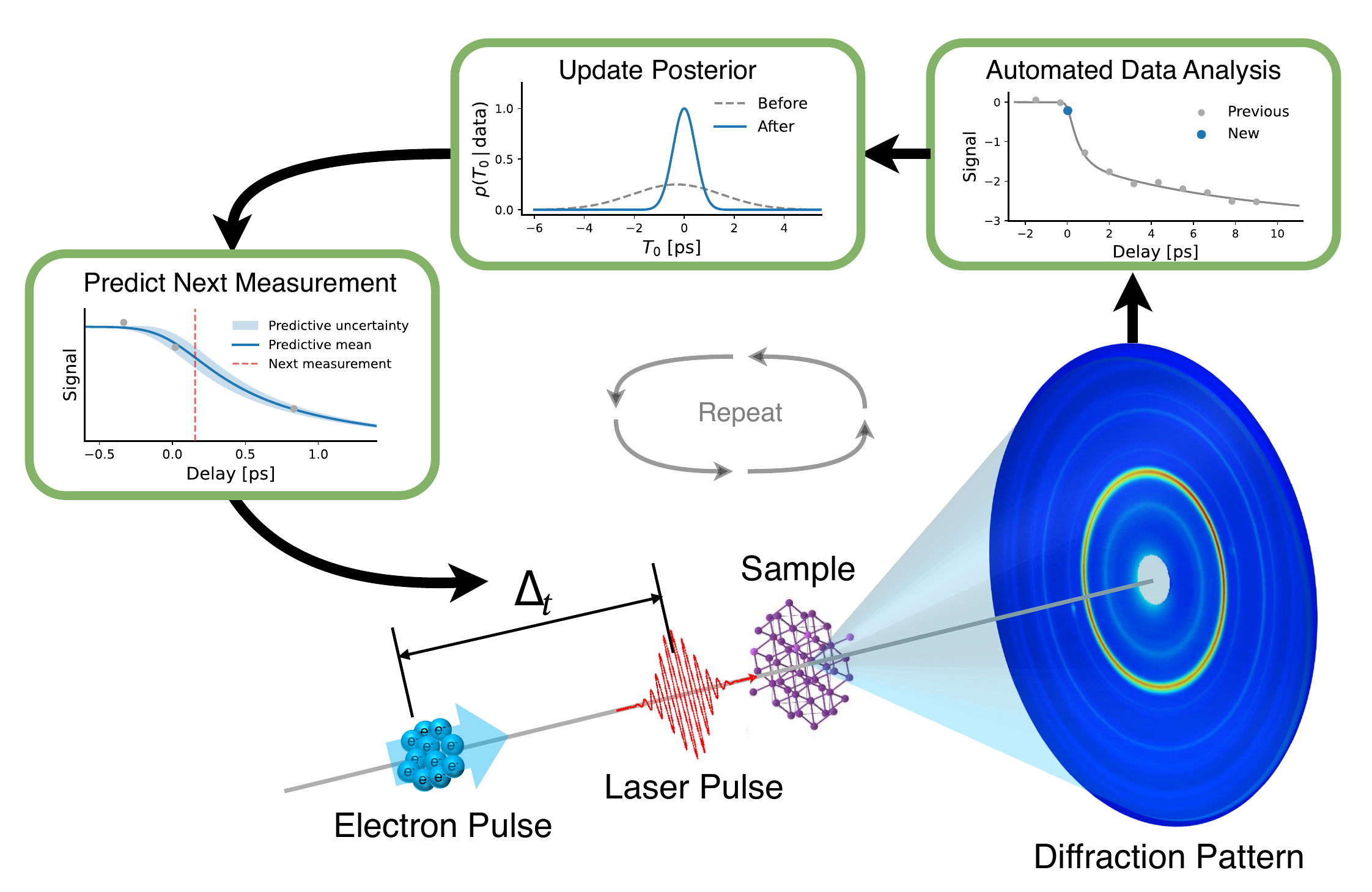}
\caption[]{Data acquisition and Bayesian optimal experimental design for time-zero determination at SLAC MeV-UED. An automated data analysis procedure extracts a signal value from the diffraction pattern. The signal value is used to update the current posterior over time-zero, which in turn informs the selection of the next measurement delay. Once the next measurement position has been predicted the laser and electron pulses are adjusted accordingly to perform the measurement. The measurement is then performed and the cycle repeats until the desired precision on time-zero is achieved.}
\label{fig1}
\end{figure*}

\begin{figure}[t]
\centering
\includegraphics[width=0.9\columnwidth]{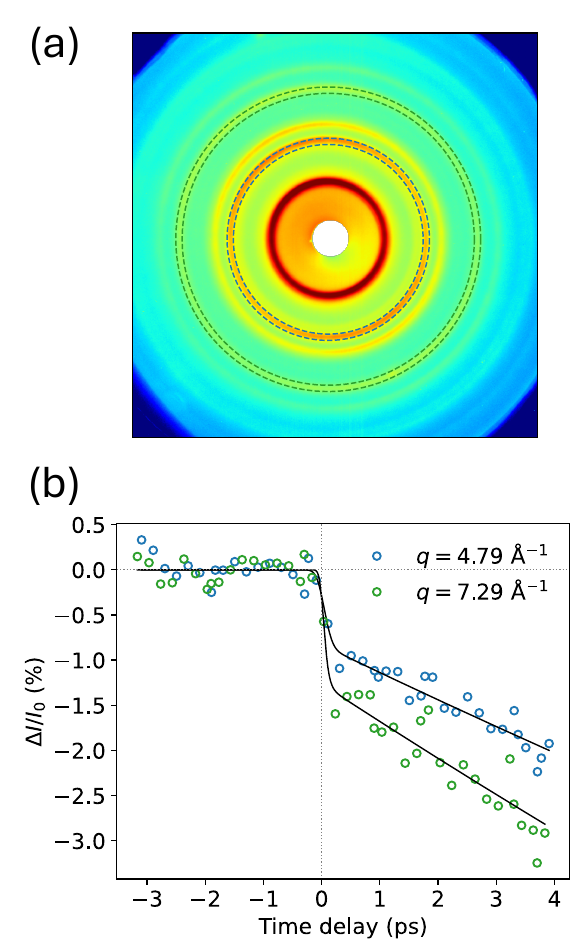}
\caption{Expert-scanned Bi pump--probe transient signals. (a) averaged Bi diffraction pattern (log scale), with the momentum-transfer windows at $q = 4.79$ and $7.29~\mathrm{\AA}^{-1}$ marked by dashed rings. (b) Transient Debye--Waller signal in the two windows from the expert fine scan, with fits of the forward model of Eq.~(1) (black lines).}
\label{fig2}
\end{figure}

\textbf{Physics-based model of the pump--probe transient.} 
Photoexcitation of the bismuth film initiates a rapid transfer of energy from the electronic system to the lattice, increasing the atomic mean-square displacement and suppressing the Bragg-peak intensities through the Debye--Waller effect~\cite{fritz2007,sokolowski2003}. 
For the moderate suppression levels used here, the differential diffraction signal is well described by a sum of two exponential components from a fast component associated with initial electron--phonon energy transfer, and a slower component reflecting subsequent lattice thermalization. 
The finite temporal resolution of the instrument, set by the pump pulse duration, the electron bunch length, and the pump--probe timing jitter, is modeled as a Gaussian instrument response function (IRF) of width $\sigma_\mathrm{IRF}$. 
The measured signal at pump--probe delay $\xi$ is modeled as the convolution of the intrinsic response with the Gaussian IRF $\mathcal{G}(\xi;\sigma)$, giving the forward model
\begin{equation}
\begin{split}
S(\xi; T_0, \eta) &= y_\mathrm{shift} + \mathcal{G}(\xi-T_0;\sigma_\mathrm{IRF}) * \Theta(\xi-T_0) \\
&\quad \times \bigl[Af_1(e^{-(\xi-T_0)/\tau_1}-1) \\
&~~\qquad + A(1-f_1)(e^{-(\xi-T_0)/\tau_2}-1)\bigr] \\
\end{split}
\label{eq:forward}
\end{equation}
where $*$ denotes convolution and $T_0$ is the time-zero to be determined; $A$ is the total signal amplitude and $f_1$ is the fast fraction, so the fast and slow Debye--Waller components have amplitudes $Af_1$ and $A(1-f_1)$ with time constants $\tau_1$ and $\tau_2$, respectively; $\Theta$ is the Heaviside step function; and $y_\mathrm{shift}$ is a baseline offset.
The parameter of interest is $T_0$; the remaining seven parameters form the nuisance parameters $\eta$, as they are not of direct interest for the primary analysis.
Each scalar observation $y$ at design point $\xi$ follows a Gaussian likelihood,
\begin{equation}
p(y \mid \xi,  T_0, \eta) = \mathcal{N}\!\left(y \mid S(\xi; T_0,\eta),\, \sigma_\mathrm{n}^2\right),
\label{eq:likelihood}
\end{equation}
where $\sigma_\mathrm{n}$ is the measurement noise standard deviation.

Both experimental design algorithms described below operate on this common forward model.
In this context inference will refer to analysis after data collection and design selection is guidance of experiments.
The prior distributions are listed in Table~\ref{tab:priors}; they are broad and uninformative over physically plausible ranges, with the exception that the lower bound $f_1 \geq 1/6.5$ excludes the weakly-identified regime where the fast component falls below the noise floor set by $\sigma_\mathrm{IRF}$ and $\sigma_n$, making the signal near $T_0$ indistinguishable from a single-exponential transient.
The design selection methods both utilize a different prior while performing \textit{design} selection, as discussed below.

\begin{table}[h]
\caption{Prior distributions for all model parameters. All priors are uniform $\mathcal{U}(a,b)$.}
\label{tab:priors}
\begin{ruledtabular}
\begin{tabular}{lll}
Parameter & Symbol & Range \\
\hline
Time zero            & $T_0$                    & $[0,\,266]$~ps \\
Total amplitude      & $A_\mathrm{total}$       & $[1.5,\,6.0]$ \\
Fast fraction        & $f_1$                    & $[1/6.5,\,0.6]$ \\
Fast time const.     & $\tau_1$                 & $[0.2,\,1.0]$~ps \\
Slow time const.     & $\tau_2$                 & $[1.0,\,20.0]$~ps \\
Noise scale          & $\sigma_n$               & $[0.2,\,1.1]$ \\
Baseline offset      & $y_\mathrm{shift}$       & $[-0.5,\,0.5]$ \\
IRF width            & $\sigma_\mathrm{IRF}$    & $[0.1,\,0.2]$~ps \\
\end{tabular}
\end{ruledtabular}
\end{table}

\textbf{Online BOED} 
The likelihood defined in Eq.~\eqref{eq:likelihood} is used to perform online BOED.
The posterior over the physics parameters $(T_0, \eta)$ is approximated by a mean-field variational guide $q_\phi( T_0,\eta)$ where each parameter's marginal is represented as a Normal distribution with learnable mean and scale.
The guide $q_\phi$ is fit by maximizing the evidence lower bound, 
\begin{equation}
    \mathbb{E}_{q_\phi( T_0,\eta)}[\log p(y \mid t,  T_0, \eta)] - D_{\mathrm{KL}}(q_\phi( T_0,\eta) | p( T_0,\eta)),
    \label{eq:elbo}
\end{equation}
which is estimated with ten Monte Carlo (MC) samples and $D_{\mathrm{KL}}$ is the Kullback-Leibler divergence between the variational guide and the prior.
The variational parameters are optimized using Adam~\cite{kingma2017adammethodstochasticoptimization} with an exponential learning rate schedule decaying from $10^{-2}$ to $10^{-3}$ over 3000 steps. 
The learned $q_\phi( T_0,\eta)$ serves as the effective prior over $( T_0,\eta)$ in the EIG computation at the next design step.
The online BOED method requires Normal priors because training the variational guide relies on the reparameterization trick, which provides stable gradients only for smooth, parameterized families such as Normal distributions; uniform priors have no natural variational counterpart and have zero gradients almost everywhere, making them incompatible with this approach.
While alternatives such as logit-reparameterized uniform priors or normalizing-flow guides would remove this constraint, Normal priors are a pragmatic choice that keeps the closed-form KL divergence cheap to evaluate and the per-step fitting relatively fast and the simulation benchmarked performance reliable.
The amortized method is free of this constraint, so it adopts the broader uniform priors of Table~\ref{tab:priors}.

In online BOED the next delay $\xi$ is selected by maximizing the expected information gain jointly over all model parameters $(T_0, \eta)$~\cite{foster_variational},
\begin{equation}
\mathrm{EIG}(\xi) = \inf_{r}\,\mathbb{E}_{\pi( T_0,\eta)}\mathbb{E}_{p(y\mid T_0,\eta,\xi)}\!\left[\log\frac{p(y\mid T_0,\eta,\xi)}{r(y\mid \xi)}\right],
\end{equation}
where $r(y\mid \xi)=\mathcal{N}(y;\mu_\xi,\sigma_\mathrm{n}^2)$ is a per-design variational approximation to the marginal $p(y\mid \xi)$, fitted by 1000 steps of Adam. 
The density $\pi( T_0,\eta)$ represents the current prior over the model parameters, it is initialized with the original prior and updated with the posterior from the previous design step.
The variational marginal $r(y\mid\xi)$ is optimized by 1000 steps of Adam using 100 Monte Carlo samples per step; the final EIG value at each candidate is then evaluated from $10^4$ independent samples of the optimized bound. 
The design with the highest EIG over a grid of 1000 candidate delay positions is queried next.
After every ten steps with the online BOED method, the resulting posterior means and standard deviations were extracted and used as the prior in Equation~\eqref{eq:elbo} for the next ten steps.
We note that this maximizes the information gain over all parameters $(T_0,\eta)$, rather than just the parameter of interest $T_0$.
In the deployed configuration each design step takes approximately 20~s. This cost is dominated by the sequential gradient updates of the variational fits and is therefore not reduced by additional parallel compute. Further details of the online BOED approach are provided in Appendix~\ref{app:online_boed}. 

\textbf{Amortized BOED.}
The amortized approach consolidates the computational cost of inference into an offline training phase, so that at the beamline the posterior over $T_0$ and the next design point are returned in a single forward pass with no per-step optimization.

Many approaches exist for amortized BOED~\cite{dad,rl_boed,idad} but none have been demonstrated to perform well with long trajectories and nuisance parameters.
We address this by exploiting the observation that regions of high EIG overlap with regions of high posterior mass in problems with a localized experimental signature~\cite{Klein_2026}. 
In this case sampling the next delay from the current posterior over $T_0$ effectively maximizes information gain without explicit EIG computation.

Training proceeds iteratively over $K=7$ rounds on $10^6$ simulated trajectories.
Each round extends every trajectory by 10 measurements using the previous round's network as the design policy, then retrains on the full cache.
This bootstrapping produces a sequence of seven networks $\{f_0,\ldots,f_7\}$ covering trajectory lengths of 10 to 70 measurements. 
At the beamline, the network matched to the current history length is called.
The posterior network uses a DeepSet encoder~\cite{zaheer2018deepsets,Wehenkel:2026opi} to embed the measurement history, encoding the inductive bias that the posterior over $T_0$ should be permutation-invariant with respect to measurements~\cite{Wehenkel:2026opi}. 
A 15-component Gaussian mixture model head parameterizes the posterior over $T_0$. 
At deployment, the network is conditioned on the full measurement history regardless of the trajectory length seen during training.
All architecture details are given in Appendix~\ref{app:amortized}.

\section{Results}

All experiments were performed at the SLAC MeV-UED facility~\cite{MEVUED}, operating in transmission geometry with an electron beam energy of 3.12~MeV, a bunch charge of 10~fC, a repetition rate of 540~Hz, and an overall instrument temporal resolution of approximately 150~fs (FWHM). 
A 46-nm polycrystalline bismuth film on a 15-nm Si$_3$N$_4$ membrane served as the diagnostic sample; bismuth is the standard time-zero diagnostic at the facility owing to its strong and well-characterized Debye--Waller response at moderate excitation densities~\cite{sokolowski2015}.
The film was photoexcited by 800~nm laser pulses at incident fluences of 2--5~mJ/cm$^2$, with the pump intensity controlled by a half-wave plate and polarizer, which also enabled the reduced-fluence runs used to test robustness at low signal-to-noise ratio. 
Diffraction patterns were recorded on a phosphor screen imaged by an electron-multiplying CCD with 2~s exposure for each acquisition. 
The pattern center was determined by an automated ring-finding procedure and the pattern was azimuthally integrated.
The scalar observation passed to the design algorithms is the pump-induced relative intensity change $\Delta I/I$, where $I$ is the diffracted intensity of the Bragg peaks integrated over a fixed momentum-transfer window in the pump-off pattern, and $\Delta I = I_\mathrm{on} - I_\mathrm{off}$ is the difference between the pump-on and pump-off patterns.
The pump--probe delay was set by a motorized double-pass optical delay stage, 1~mm of stage travel corresponding to 6.67~ps of delay, scanned here over a 40~mm (approximately 270~ps) search window. 
The full measurement loop, comprising delay-stage motion, data acquisition, signal extraction, and query of the design algorithm for the next delay, ran autonomously through \textsc{Xopt}~\cite{xopt} interfaced to the facility EPICS control system~\cite{epics}, with each query consisting of either a single acquisition or an average of five acquisitions at the same delay.
Closed-loop measurements were conducted in the beam-time campaign as shown in Fig.~\ref{fig1}.

All methods were initialized with ten equally spaced measurements across the full delay range. These measurements seed both BOED algorithms with an initial history and provide a rapid prior calibration check at the beamline. To isolate the effect of each design strategy all runs are analyzed with a unified inference pipeline using the uniform priors of Table~\ref{tab:priors} (with the refinements noted below), including the online BOED runs whose design phase used Normal priors; this ensures that differences in posterior sharpness reflect design quality rather than prior assumptions. This provides a comparison between different approaches where better design selection should yield sharper posteriors. The prior calibration check on the initialization measurements revealed that the $y_\mathrm{shift}$ baseline lay outside its training range; the prior was therefore widened to $\mathcal{U}[-5, 1]$ for all inference runs.
Based on previous studies of thin Bi films~\cite{sokolowski2015,bai2026}, the inference priors on $\tau_1$ and $\tau_2$ were refined to $\mathcal{U}[0.05, 0.5]$~ps and $\mathcal{U}[1.5, 6]$~ps. We report the 95\% Bayesian credible interval from the 2.5\% and 97.5\% quantiles. Details of the importance-sampling procedure are provided in Appendix~\ref{app:importance_sampling}. Simulated datasets were used to test the inference procedure, which recovers the true $T_0$ within the quoted credible intervals across the simulated conditions.

\subsection{Simulation based validation}
To test the efficiency of the proposed BOED strategies, we ran simulation benchmarks against a human expert baseline. 
The expert strategy performs two phases, totaling 80 measurements. 
In the coarse phase, five shots are taken at each of ten equally-spaced points across the full delay range, completing all repetitions at a point before advancing; these averages are used to detect the transition region. 
A threshold is set at the midpoint between the pre-transition baseline and the signal minimum, identified as the last plateau point and the first point below threshold after the drop.
In the fine scan phase, five shots are taken at each of six evenly-spaced points within this detected transition window, yielding a focused characterization of the time-zero region.

\begin{figure}[t]
\centering
\includegraphics[width=0.9\columnwidth]{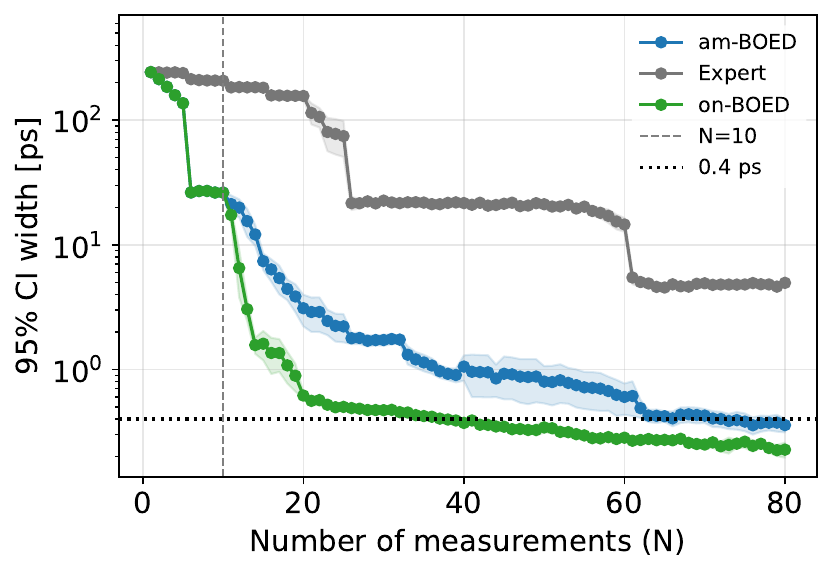}
\caption{Convergence of 95\% confidence interval widths of the posterior over $T_0$ as a function of the number of measurements for different design strategies in simulation.}
\label{fig:simulation_results}
\end{figure}

Simulated data is acquired using all approaches across 5 parameter sets $\{\theta_i, \eta_i\}_{i=1}^5$, each drawn from the prior defined in Table~\ref{tab:priors}.
The convergence of the different approaches is evaluated by tracking 95\% confidence interval widths of the posterior over $T_0$ as a function of the number of measurements.
This is shown in Fig.~\ref{fig:simulation_results} where we can see that both the amortized BOED approach and the online BOED approach yield posteriors with widths almost an order of magnitude tighter than the human expert baseline.
The amortized approach performs comparably to online BOED, achieving rapid convergence of the posterior widths.
The target $T_0$ uncertainty is defined as a 95\% CI width of $\sim$400\,fs, corresponding to a standard deviation below 100\,fs on the $T_0$ posterior, assuming an approximately Gaussian posterior.
Both approaches reach the target regime within 80 measurements.

In contrast to the adaptive BOED approaches, the human expert strategy in Fig.~\ref{fig:simulation_results} exhibits flat regions in the measurement sequence.
This appears because information about $T_0$ is contained in the sloped region of the signal, and the human expert expends measurements in the flat regions that provide little new information.

\subsection{Experimental results}
\begin{figure*}[t]
    \centering
    \includegraphics[width=\textwidth]{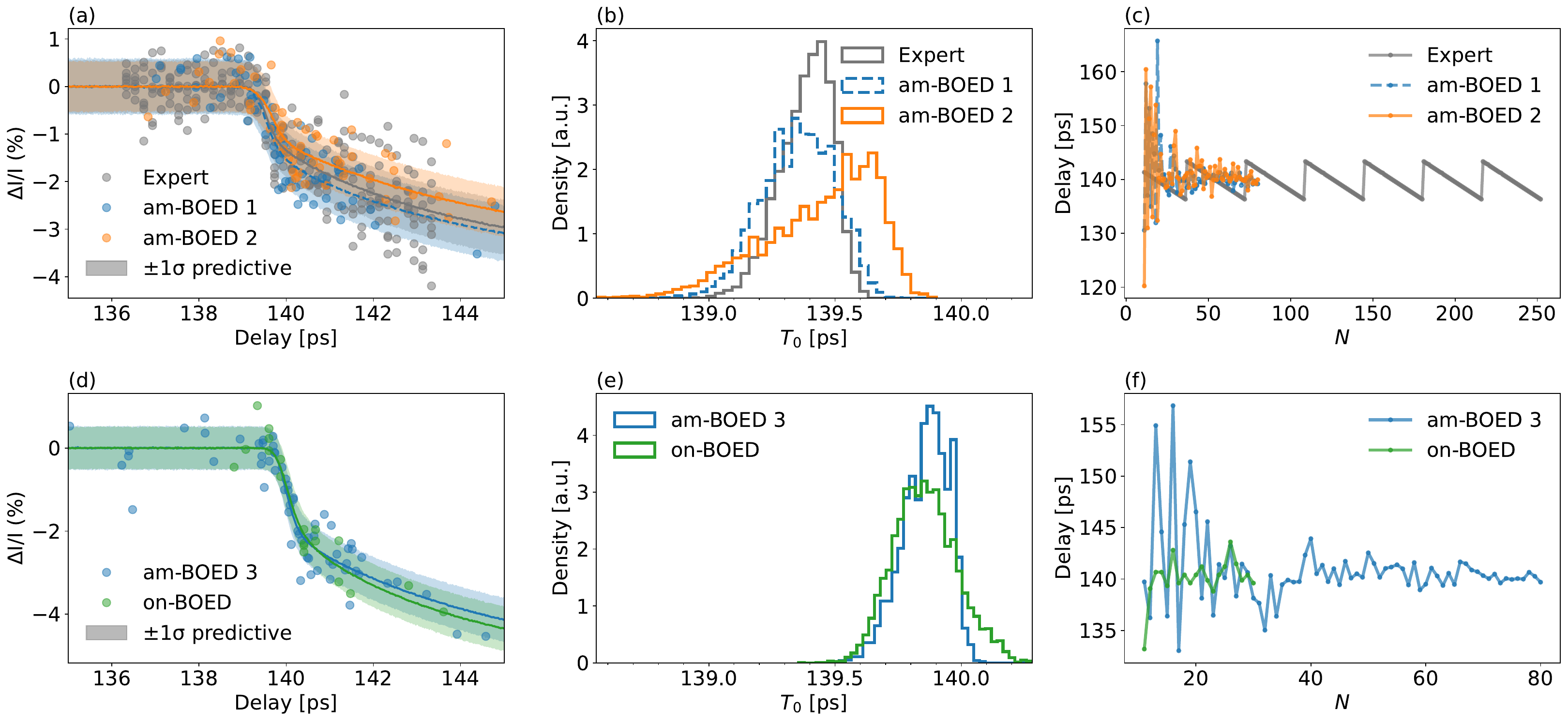}
     \caption{Time-zero determination in the two alignment epochs, separated by a realignment that shifted $T_0$ by approximately 0.5~ps. (a)--(c) First epoch: expert scan and amortized BOED runs 1--2. (d)--(f) Second epoch: amortized BOED run 3 and the online BOED run. (a),(d) Signal versus delay with the posterior predictive mean and $\pm1\sigma$ band; vertical lines mark the posterior mean $T_0$. (b),(e) $T_0$ posteriors on a common delay axis. (c),(f) Proposed delay versus measurement number, converging to $T_0$ (dashed line); search was initialized with a ten-point uniform scan in a 270 ~ps window. The expert scan used 250 acquisitions; each am-BOED run 80 measurements; the online BOED run 30 measurements.}
    \label{fig3}
\end{figure*}

\textbf{Pump--probe signal characterization.} Figure~\ref{fig2} characterizes the observable underlying all time-zero measurements. Panel (a) shows the Bi diffraction pattern averaged over two scan runs, with the momentum-transfer windows at $q = 4.79$ and $7.29~\mathrm{\AA}^{-1}$ marked; panel (b) shows the transient Debye--Waller signal extracted in these windows from the expert fine scan, with baselines subtracted and the delay axis referenced to the fitted $T_0$. The pump-induced suppression develops on two timescales and is well described by the forward model of Eq.~\eqref{eq:forward}, fitted independently to each window. The suppression is approximately twice as deep at $q = 7.29~\mathrm{\AA}^{-1}$ as at $4.79~\mathrm{\AA}^{-1}$, consistent with the $q^2$ scaling of the Debye--Waller effect and confirming the thermal origin of the transient. The highest-$q$ window therefore provides the largest signal contrast and was used as the scalar observation supplied to the BOED algorithms.

\textbf{Time-zero determination.}
Data was acquired first with an expert run to establish a baseline for the time-zero determination.
Three runs of the amortized BOED approach were conducted following the expert run as well as a single run of the online BOED approach.
During data taking the beam drifted and required realignment, which introduced a shift in the time-zero position, separating the measurements into distinct alignment epochs.
Measurements during each of these epochs are shown in Fig.~\ref{fig3}.

The expert fine scan used 250 measurements and provides a similar level of precision in determining $T_0$ as the BOED approaches that used at most 80 measurements.
As expected from the simulated results, the online BOED approach achieves $T_0$ posterior concentration faster than the amortized BOED approach and is therefore more data efficient.
However, the increased cost of the online BOED approach, in terms of per-step computational time for acquisition optimization, means that overall only 30 measurements total were performed.

Within each alignment epoch, repeated runs produce consistent posterior predictive distributions and $T_0$ estimates. 
The second amortized run is an instructive exception: its $T_0$ posterior is broader than those of neighboring runs and shifted toward the post-realignment value, with the nuisance posteriors shifting accordingly (Appendix~\ref{app:beam_line_app}). These signatures indicate the pump--probe overlap was already drifting during this run, the same drift that subsequently triggered the realignment.
Between the different alignment epochs $T_0$ drifted by approximately $0.5$~ps. These agreements provide a stringent cross-check: the first epoch anchors the automated methods to the expert reference, while in the second epoch, with no expert present, two entirely different design policies agree on independently acquired data. Since all runs share the same inference, this tests the designs rather than the model, whose adequacy is assessed separately through the posterior predictive distributions and the simulation studies.

\begin{figure}[t]
    \centering
    \includegraphics[width=0.9\columnwidth]{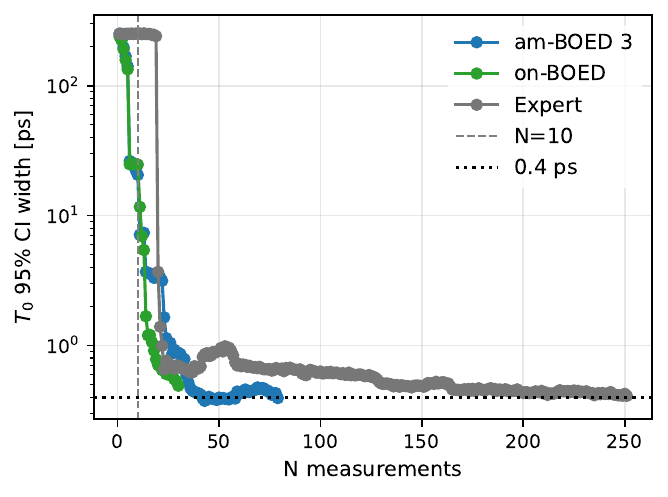}
    \caption{Marginal posterior confidence interval (CI) width for $T_0$ as a function of the number of measurements for the amortized BOED third run (am-BOED 3) and the online BOED run.}
    \label{fig:parameter_convergence}
\end{figure}

\textbf{Parameter convergence.}
During the initialization grid scan the posterior over $T_0$ is orders of magnitude less precise than targeted, as shown in Fig.~\ref{fig:parameter_convergence}. Once the active data acquisition methods are employed, the posterior over $T_0$ shrinks rapidly toward the target width. The amortized BOED run reaches the target width of $\sim$0.4~ps within 45 measurements; the online BOED run narrows the posterior faster per measurement but ended after 30 measurements, just above the target. The expert scan reaches the same width only after approximately 250 measurements. Beyond 45 measurements the posterior width of the amortized run stabilizes at the target and fluctuates around it. This behavior never appears in simulation, where the model is exact. Its presence here therefore indicates a residual mismatch between the model and the experiment.

\begin{figure}[t]
    \centering
    \includegraphics[width=\columnwidth]{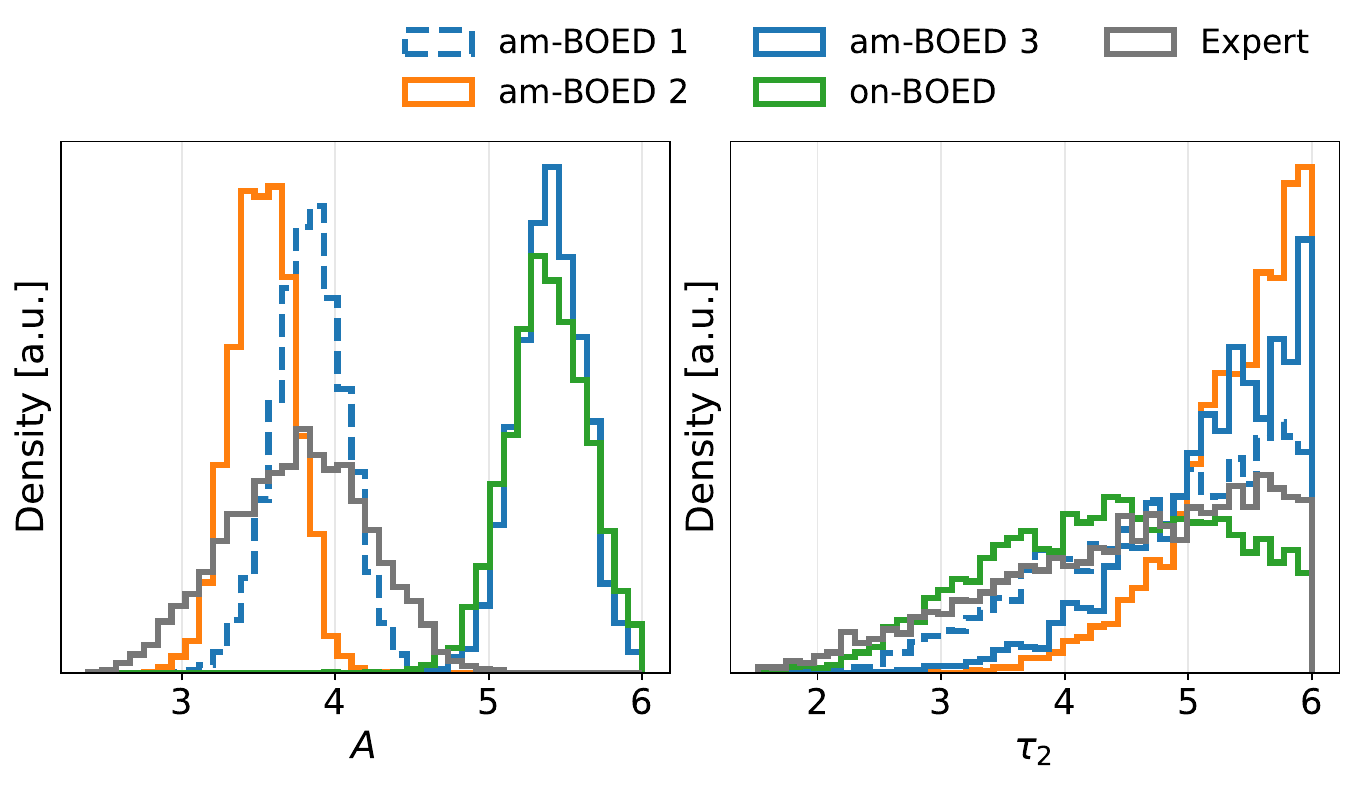}
    \caption{Posterior distributions of the amplitude $A$ and slow time constant $\tau_2$. The first alignment epoch comprises the expert scan and am-BOED 1--2, the second alignment epoch comprises am-BOED 3 and the online BOED run.}
    \label{fig:full_posteriors}
\end{figure}

\textbf{Posterior distributions.}
The two time constants of the forward model correspond to distinct stages of the lattice response: $\tau_1$ describes the fast initial rise of the atomic mean-square displacement as the lattice adjusts to the photoinduced softening of the interatomic potential, while $\tau_2$ describes the subsequent transfer of the electronic excess energy to the lattice through electron--phonon coupling. The inferred nuisance posteriors serve as consistency checks of the forward model rather than measurements of the material response, they are consistent with this picture and with dedicated studies of the same sample system (full posteriors for all parameters and runs are shown in Appendix~\ref{app:beam_line_app}). 
The $\tau_2$ posteriors are concentrated above approximately 3~ps, in line with the electron--lattice equilibration times of 2--4~ps reported for thin Bi films~\cite{sokolowski2015,bai2026}, which for the present film (46-nm thickness) interpolate to approximately 3~ps; within the restricted analysis window the upper side is only weakly constrained, and all runs except the online BOED retain weight up to the 6~ps prior bound (Fig.~\ref{fig:full_posteriors}). This is a consequence of the design objective: both policies concentrate measurements near the transient onset, where the $T_0$ information is highest, rather than in the long-delay tail that constrains $\tau_2$.

The fast fraction $f_1 \approx 0.3$--$0.4$ is consistent with the $\sim$40\% fast amplitude fraction reported in \cite{sokolowski2015}. In contrast, $\tau_1$ and $\sigma_\mathrm{IRF}$ remain prior-dominated. For $\tau_1$ this reflects the state of the field rather than a limitation of the method: reported values track the instrument resolution, from several hundred fs~\cite{sokolowski2015} to 87--162~fs~\cite{bai2026}, and the broad posterior obtained here states the same fact.

Beyond these constants, the posteriors carry information about the experimental conditions. The amplitude distributions shift between alignment epochs (Fig.~\ref{fig:full_posteriors}), with the runs after realignment showing a markedly larger amplitude, consistent with an increased effective pump fluence after the pump--probe overlap was re-established. The smaller shift between the first and second amortized runs mirrors the overlap drift identified above. 

\section{Discussion and Conclusion}

We have demonstrated automated pump--probe time-zero determination at the SLAC MeV-UED facility using Bayesian optimal experimental design. Two implementations, built on a common physics-based forward model of the photoexcited bismuth transient, ran fully autonomously in closed loop at the beamline: an online method that re-optimizes the acquisition after every measurement, and an amortized method whose offline-trained posterior network returns the posterior and the next delay in a single forward pass. Evaluated with a unified inference analysis applied identically to every dataset, both reached the precision of the conventional expert procedure within 50 measurements instead of 250, and both detected and re-localized a 0.5~ps realignment-induced shift of time-zero without operator intervention.

Because time-zero must be re-established at every experiment start and after every drift, this reduction is earned repeatedly over a running period, and the posterior width replaces by-eye judgment with a quantitative stopping criterion. The two implementations achieve the same outcome at different computational cost: the online method needs no pretraining but spends twenty seconds per step, while the amortized network responds in milliseconds after one offline training. The choice between them depends on whether beam time or loop latency is the binding constraint of the deployment.

The campaign also showed how such methods fail. Three prior misspecifications occurred, with severity set by the identifiability of the affected parameter: the baseline offset was identified from the initialization data and corrected by widening the inference prior; the amplitude fell outside the training support at reduced fluence and caused a localization failure (Appendix~\ref{app:low_fluence}); Prior errors matter in proportion to parameter identifiability, and the posterior predictive flags the damaging case at runtime. The method should accordingly be read as measuring $T_0$ given externally anchored response parameters, not as characterizing the response itself.

Several extensions follow. Posteriors over stable parameters could seed later recalibrations, with inflation to guard against condition changes; the design objective could marginalize the nuisance parameters out~\cite{bartuska2024} or include them as targets, recovering quantities such as the instrument response width; and richer forward models, for example including the damped oscillation of a coherent phonon~\cite{fritz2007,sokolowski2003}, would extend the approach toward adaptive measurement of dynamics. The approach transfers directly to temporal-overlap determination on other diagnostic samples and at X-ray free-electron-laser facilities, and to analogous timing calibrations, such as photoinjector Schottky scans. As drift-aware automated calibration, it represents a concrete step toward ultrafast user facilities that maintain their own temporal reference without expert intervention.

\bibliography{apssamp}
\begin{acknowledgments}
This work was supported by the U.S. Department of Energy Office of Science, Office of Basic Energy Sciences under Contract No. DE-AC02-76SF00515. The SLAC MeV-UED program is supported by the U.S. Department of Energy Office of Science, Office of Basic Energy Science under FWP 10075. S.K. was supported by the Department of Energy, Laboratory Directed Research and Development program at SLAC National Accelerator Laboratory, under contract DE-AC02-76SF00515.
\end{acknowledgments}

\textbf{Author contributions.} S.K. developed the amortized BOED method and its training pipeline and performed the unified Bayesian analysis of all runs. Z.Z., D.K., S.B., and S.P. carried out the closed-loop measurements, with S.B. and S.P. also supporting facility operation and sample preparation. X.C. contributed to the signal analysis. A.E., D.R., and R.J.E. provided guidance and programmatic support. R.R. developed the online BOED method and its implementation. S.G. co-developed the amortized method and its deployment and analysis. F.J. conceived and supervised the project, led the beam-time experiments, established the signal-extraction methodology, and directed the physical interpretation of the results. All authors discussed the results and contributed to the manuscript.

\textbf{Competing interests} The authors declare no competing interests.

\section*{Code and data availability.}
The code implementing both BOED methods is openly available at \href{https://github.com/sambklein/ued_boed}{\texttt{github.com/sambklein/ued\_boed}}. The online method is built on Pyro~\cite{bingham2019pyro} and BoTorch~\cite{balandat2020botorch} and deployed through Xopt~\cite{xopt} and EPICS~\cite{epics}; the amortized posterior network is implemented and trained in PyTorch~\cite{pytorch}. The data presented in this paper are available from the corresponding author upon reasonable request.

All code is written in Python~\cite{python3}, the development environment was managed with pixi~\cite{pixi} and workflows were orchestrated with Snakemake~\cite{snakemake}.
Numerical work throughout relies on NumPy~\cite{numpy} and SciPy~\cite{scipy}, with scikit-learn~\cite{scikitlearn} for auxiliary statistical utilities.
Simulated and observed spectra are stored and manipulated with h5py~\cite{h5py}, xarray~\cite{xarray}, and pandas~\cite{pandas}, and all figures are produced with Matplotlib~\cite{matplotlib}.

\appendix

\section{Amortized BOED: architecture and training details}
\label{app:amortized}

The posterior network follows the DeepSet architecture~\cite{zaheer2018deepsets} where each measurement $(t_i, y_i)$ is first mapped independently by a small MLP $\phi$ to a fixed-dimensional embedding vector.
These per-measurement embeddings are then summed to produce a single aggregated representation, which is passed through a second MLP $\rho$ to obtain a latent summary of the full dataset. 
This design makes the network permutation-invariant with respect to measurement order and naturally handles datasets of varying size. 
The latent summary is then fed into a Gaussian mixture model (GMM) head that outputs a flexible density over $T_0$.
Table~\ref{tab:arch} summarizes the network hyperparameters used in the deployed model.
The full training procedure is summarized in Algorithm~\ref{alg:training}.

\begin{table}[h]
\caption{Amortized posterior network hyperparameters. The network uses the DeepSet factorization $\rho(\sum_i \phi(x_i))$, where $\phi$ and $\rho$ are MLPs with the hidden layer widths shown.}
\label{tab:arch}
\begin{ruledtabular}
\begin{tabular}{lc}
 & $T_0$-only \\
\hline
Encoding dim & 64 \\
$\phi$ hidden layers & [128, 128] \\
$\rho$ hidden layer & [128] \\
GMM components & 15 \\
GMM hidden dim & 256 \\
Output dim & 1 \\
\end{tabular}
\end{ruledtabular}
\end{table}

\begin{figure}[h]
\noindent\rule{\columnwidth}{0.4pt}
\textbf{Algorithm 1: Amortized Posterior Network Training}
\vspace{2pt}
\begin{algorithmic}[1]
\Require Prior $p(T_0, \eta)$, forward model $S(\cdot;\,T_0,\eta)$,
         $N = 10^6$ trajectories, $K = 7$ rounds
\Ensure Serialized networks $f_0, f_1, \ldots, f_K$
\For{$i = 1$ \textbf{to} $N$}
    \State Draw $(T_0^i, \eta^i) \sim p(T_0, \eta)$
    \State Evaluate $S$ at 10 uniformly-spaced delays $\to$ initial history $\mathcal{H}_i^0$
\EndFor
\State Train $f_0$ on $\{(\mathcal{H}_i^0,\,T_0^i)\}_{i=1}^N$ for 40 epochs with early stopping on validation NLL
\For{$k = 1$ \textbf{to} $K$}
    \For{$i = 1$ \textbf{to} $N$}
        \State Sample 10 delays $\xi_1,\ldots,\xi_{10} \sim f_{k-1}(\cdot \mid \mathcal{H}_i^{k-1})$
        \State Evaluate $S$ at $\xi_1,\ldots,\xi_{10}$; append to history $\to \mathcal{H}_i^k$
    \EndFor
    \State Train $f_k$ on $\{(\mathcal{H}_i^k,\,T_0^i)\}_{i=1}^N$ for 40 epochs with early stopping on validation NLL
\EndFor
\Statex
\Statex \textit{At inference:} given history $\mathcal{H}$ of $n$ measurements,
\Statex \phantom{\textit{At inference:} }call $f_k$ where $k = \lfloor(n - 10)/10\rfloor$,
\Statex \phantom{\textit{At inference:} }draw next design from $f_k(\cdot \mid \mathcal{H})$
\end{algorithmic}
\noindent\rule{\columnwidth}{0.4pt}
\caption{Amortized posterior network training procedure. Networks $f_0,\ldots,f_K$ are trained sequentially; each serves as the design policy that extends the trajectory cache used to train the next.}
\label{alg:training}
\end{figure}

The key design choice in Algorithm~\ref{alg:training} is the bootstrapping policy where rather than drawing designs uniformly or computing EIG explicitly, each network $f_{k-1}$ acts as its own design policy for constructing the training data for $f_k$.
Sampling the next delay from the current posterior over $T_0$ concentrates measurements in the region of highest posterior mass, which in this problem overlaps with high-EIG regions~\cite{Klein_2026}.
This bootstrapping ensures the training distribution is dense near $T_0$, producing informative designs without the per-step optimization cost of online BOED.

At deployment, the running history of design--observation pairs is passed in a single forward pass through $f_k$, where $k = \lfloor(n-10)/10\rfloor$ for $n$ measurements collected.
The network returns GMM parameters from which the posterior over $T_0$ and the next design are sampled in under 1~ms via TorchScript JIT compilation~\cite{pytorch}, enabling closed-loop operation with low latency.

\section{Importance-sampling analysis}
\label{app:importance_sampling}

After acquiring all $n$ measurements in a run, we perform maximum a posteriori (MAP) estimation via L-BFGS-B optimization of the negative log-likelihood defined using Eq.~\eqref{eq:likelihood} and the priors in Table~\ref{tab:priors}, with $y_\mathrm{shift}$, $\tau_1$, and $\tau_2$ set to $[-5, 1]$, $[0.05, 0.5]$~ps, and $[1.5, 6]$~ps, respectively.
The MAP is found using twenty random restarts from prior samples to escape local minima, with tight convergence criteria.
We construct data-dependent proposal bounds by evaluating the log-likelihood one-dimensionally along each free parameter with all others held at their MAP values.
The profile posterior is obtained by exponentiating and normalizing this 1D scan over 200 uniformly-spaced points per dimension.
We extract quantile-based bounds covering a central $(1-\alpha)$ credible mass, where $\alpha = 2[1-\Phi(k_{\rm bounds})]$ with $k_{\rm bounds}=5$, yielding $\alpha \approx 6 \times 10^{-7}$ (99.99994\% coverage).
This asymmetric bounding reflects the true likelihood shape, accommodating non-Gaussian posterior tails inherent to exponential fits.
Nuisance parameters with weak data support ($f_1$, $\tau_1$, $\tau_2$, $\sigma_{\rm IRF}$) are left at their prior bounds throughout.

The profile-likelihood bounds define an axis-aligned hyper-rectangle $\mathcal{B}$ in the joint parameter space $(T_0, \boldsymbol{\eta})$.
We use the uniform distribution on $\mathcal{B}$ as the proposal $q(\theta, \boldsymbol{\eta})$.
Since both the prior and the proposal are uniform on $\mathcal{B}$, the importance weights reduce to the likelihood: $\log w_i = \log p(\mathbf{y} \mid \boldsymbol{\xi}, \theta_i, \boldsymbol{\eta}_i)$.

Inference proceeds in two phases.
In Phase~1 (bound refinement), we draw $2\times 10^5$ proposals and compute log-weights.
For each free dimension we compare the mean log-weight in the outer 10\% edge zone against the middle 50\% of the proposal range.
If the interior-to-edge log-weight difference is less than 3.0, the posterior has not decayed sufficiently at that boundary and the bound on that side is expanded outward by one marginal posterior standard deviation.
This procedure repeats for up to ten cycles; the expansion step doubles every five consecutive failures on the same boundary to handle wide posteriors.
In Phase~2 (top-up sampling), we draw rounds of $5\times 10^5$ proposals from the converged bounds and accumulate their log-weights.
After each round we compute the pooled effective sample size $\mathrm{ESS} = (\sum_i w_i)^2 / \sum_i w_i^2$ across all rounds; sampling continues until $\mathrm{ESS} \geq 2000$ and the previously described bound refinement criteria are satisfied.
From the final pooled weight distribution, $n_{\rm samp} = 2000$ posterior samples are drawn with replacement proportional to normalized weights.
Importance sampling yields uncorrelated samples with no burn-in or thinning ambiguity, simplifying convergence assessment.

\section{Online BOED}
\label{app:online_boed}
The prior used for the online BOED is defined in Table~\ref{tab:priors_boed}. The means were set from the initialization scan and the preceding runs of the campaign, including the measured baseline offset, with standard deviations chosen to cover the corresponding uniform ranges of Table~\ref{tab:priors}.

\begin{table}[h]
\caption{Prior distributions for the Full-BOED implementation.
All priors are Normal $\mathcal{N}(\mu,\sigma)$.
Time constants are given in delay-stage equivalent mm; multiply by
$6.67$~ps/mm to convert to ps. $T_0$ is the absolute stage position;
$A$ and $f_1$ are derived from the notebook parameterisation
$A_1{=}Af_1$, $A_2{=}A(1{-}f_1)$.}
\label{tab:priors_boed}
\begin{ruledtabular}
\begin{tabular}{llll}
Parameter & Symbol & Prior & $(\mu,\;\sigma)$ \\
\hline
T0 stage position  & $T_0$               & $\mathcal{N}$ & $(190,\;10)$~mm \\
Total amplitude    & $A$                 & $\mathcal{N}$ & $(5.0,\;1.1)$ \\
Fast fraction      & $f_1$               & $\mathcal{N}$ & $(0.20,\;0.22)$ \\
Fast time const.   & $\tau_1$            & $\mathcal{N}$ & $(0.10,\;0.10)$~mm \\
Slow time const.   & $\tau_2$            & $\mathcal{N}$ & $(1.0,\;1.0)$~mm \\
Baseline offset    & $y_\mathrm{shift}$  & $\mathcal{N}$ & $(-3.5,\;0.5)$ \\
IRF width          & $\sigma_\mathrm{IRF}$ & $\mathcal{N}$ & $(0.10,\;0.10)$~mm \\
\end{tabular}
\end{ruledtabular}
\end{table}

\section{Beam line results}
\label{app:beam_line_app}

\begin{figure*}[t]
    \centering
    \includegraphics[width=\textwidth]{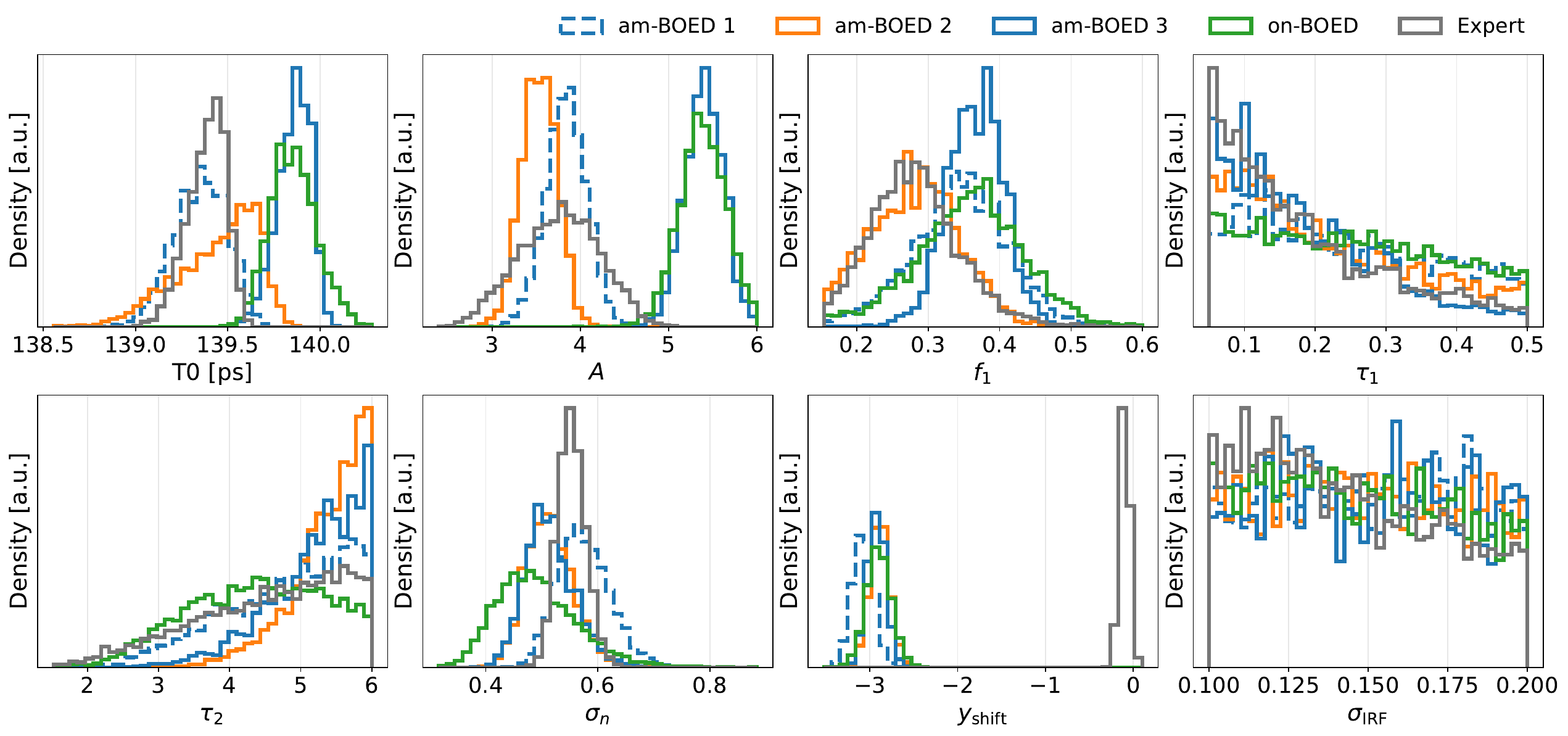}
    \caption{Posterior distributions for all model parameters for the three amortized BOED runs, the online BOED run, and the expert scan. The first alignment epoch comprises the expert scan and am-BOED 1--2, the second alignment epoch am-BOED 3 and the online BOED run.}
    \label{fig:full_posteriors_app}
\end{figure*}

The full set of posterior distributions for all runs is shown in Figure~\ref{fig:full_posteriors_app}.
We observe that between different runs these parameters can vary significantly, with runs within the same epoch showing more consistent behavior.
For example, the third amortized BOED is most similar to the online BOED run.
The first and second amortized BOED runs are shifted from the online BOED run, and the first and second run are also shifted from each other.
The latter effect is expected to be caused by beam drift during the course of the experiment.

The $y_\mathrm{shift}$ posteriors separate by acquisition mode, not by epoch. Steady-state heating under 540~Hz excitation suppresses the baseline in all runs; the expert analysis removes it by referencing to the pre-time-zero mean, which requires a completed scan, while the autonomous runs absorb it in $y_\mathrm{shift}$. A constant offset is captured exactly by this parameter and affects no other.

\section{Reduced fluence and prior misspecification}
\label{app:low_fluence}

\begin{figure}[t]
    \centering
    \includegraphics[width=0.9\columnwidth]{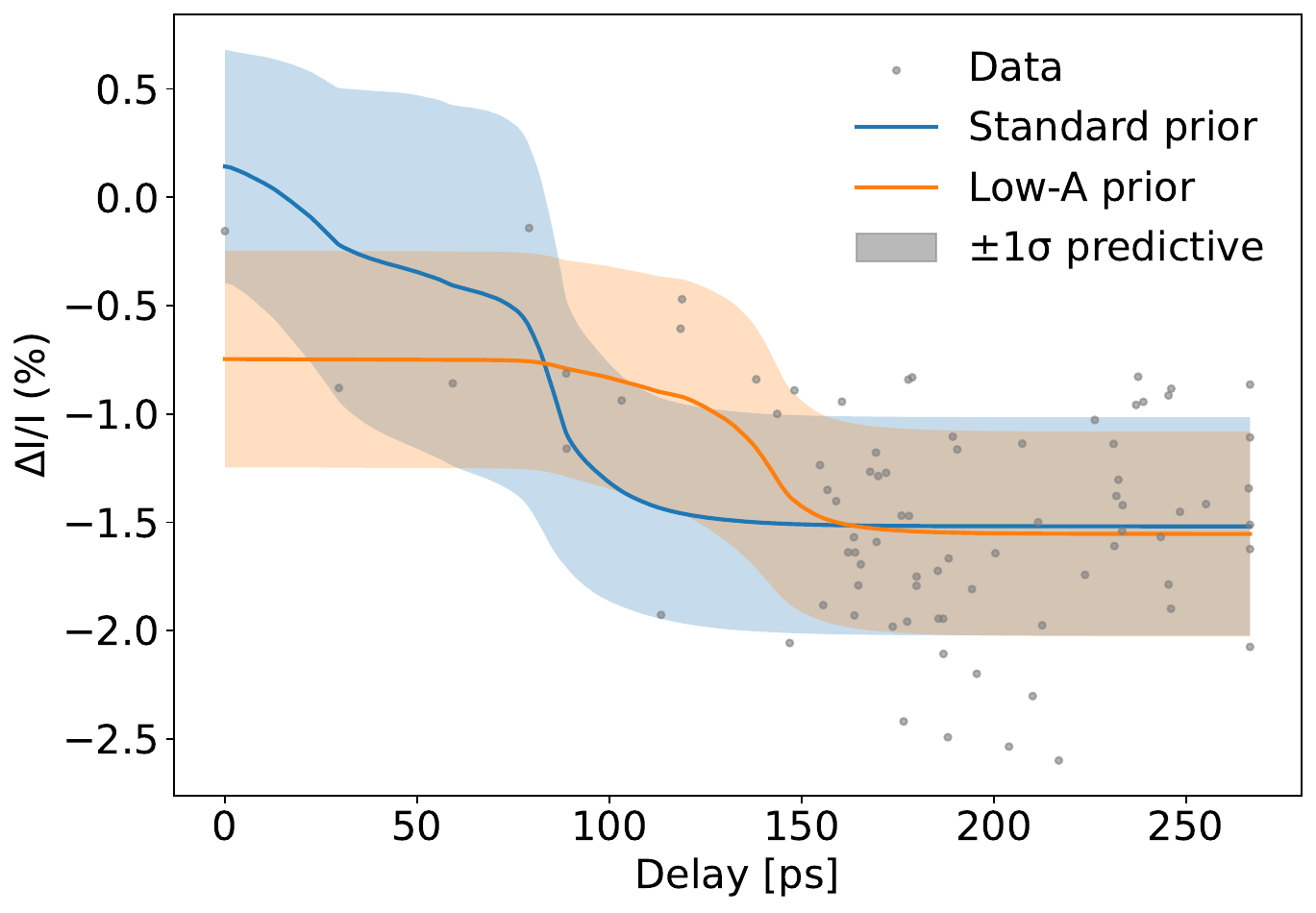}
    \caption{Reduced-fluence amortized run: measured signal (gray) with posterior predictive distributions under the training prior (blue) and with the amplitude prior extended below the training range (orange). Under the training prior the true transient amplitude lies outside the prior support and the inferred onset is displaced by roughly 50~ps.}

    \label{fig:low_fluence}
\end{figure}

One amortized run was acquired at reduced pump fluence, where the transient amplitude falls to approximately 0.8, below the lower bound of the amplitude prior ($A \geq 1.5$) used for training and inference. The consequences are shown in Fig.~\ref{fig:low_fluence}: under the training prior the model cannot represent the small-amplitude transient, the posterior becomes multimodal, and its predictive distribution places the onset roughly 50~ps from the true position; the design policy, guided by the same model, correspondingly concentrated measurements away from the informative region. Re-analysis with the amplitude prior extended below the training range shifts the inferred onset to the expected delay region. This failure mode is characteristic of amortized methods, which are valid only within their training prior: a change in operating conditions, here the pump fluence, moved the data outside it. The mismatch is detectable from the posterior predictive alone, providing a practical runtime diagnostic. Because reduced-fluence operation is the relevant regime for damage-sensitive samples, extending validity to it is a priority for deployment; amplitude normalization of the observations, exploiting the linearity of the model in the amplitude, and retraining over a wider prior are both straightforward remedies left to future work.

\end{document}